\documentclass[a4paper,11pt]{amsart}
\usepackage[utf8]{inputenc}
\usepackage[english]{babel}
\usepackage{amsaddr}
\usepackage{mathrsfs}
\usepackage{amssymb}
\usepackage{hyperref}
\usepackage{graphicx,color}
\usepackage{amsthm}
\usepackage[dvipsnames]{xcolor}
\usepackage[normalem]{ulem}
\usepackage{cancel}
\usepackage{float}
\usepackage{enumitem}
\usepackage{amsmath}
\usepackage{enumitem}
\usepackage{cite}
\theoremstyle{definition}
\theoremstyle{plain}
\theoremstyle{remark}

\begin{document}
\title[Validation and comparison of MFMJD for Finland, UK and US]{Empirical Validation and Comparative Study of the Mixed Fractional Merton Jump-Diffusion Model for Finland, UK and US Markets}
\date{\today}
\author[
Agboeke, Almani, Gasbarra, Shokrollahi, and Sottinen
]{
Joy Agboeke, \\
Hamidreza Maleki Almani,\\
Dario Gasbarra,\\
Foad Shokrollahi, \\
Tommi Sottinen, \\	
}
\address{Department of Mathematics and Statistics,\\ School of Technology and Innovations, University of Vaasa,\\ P.O. Box 700, FIN-65101 Vaasa, FINLAND}

\begin{abstract}
Understanding long-memory dynamics and exposure to market shocks is essential for financial risk assessment and investment decision-making. This study examines these characteristics across the Finnish (OMXH25), UK (FTSE100), and US (S\&P500) equity markets using a Mixed Fractional Merton Jump Diffusion (MFMJD) model estimated through a Monte Carlo expectation-maximization framework. Using daily data from January 2021 to June 2025, the results reveal significant cross-market differences in persistence and risk composition. Finland exhibits the strongest long-memory characteristics and the largest relative contribution of fractional risk. Although Brownian fluctuations dominate daily return variance, market shocks constitute a distinct source of financial uncertainty. Information criteria favour the MFMJD model over its jump-free benchmark, supporting the joint modelling of long memory and discontinuous price movements. These findings contribute to understanding heterogeneous risk dynamics across developed equity markets and offer implications for portfolio diversification, financial resilience, and risk management, particularly within the Finnish financial system.
\end{abstract}



\maketitle

\section{Introduction}
Understanding the stochastic behaviour of equity markets is essential for financial risk assessment, portfolio management, and investment decision-making. Equity returns frequently exhibit departures from the assumptions of classical diffusion models, including heavy-tailed distributions, abrupt price movements, and long range dependence. These characteristics motivate the development of stochastic models capable of representing both continuous fluctuations and discontinuous market adjustments. Early contributions by Mandelbrot \cite{Mandelbrot1963} highlighted the limitations of Gaussian assumptions in financial return modelling, while Merton \cite{Merton1976} introduced jump-diffusion dynamics to account for discontinuous price movements.

Fractional Brownian motion provides an additional framework for representing dependence in stochastic processes. Its mathematical foundations were developed by Mandelbrot\cite{Mandelbrot1968}, while Cheridito \cite{Cheridito2001} investigated mixed fractional Brownian motion obtained by combining
standard and fractional Brownian components. Integrating fractional dependence with jump-diffusion dynamics offers a flexible modelling framework in which continuous volatility, temporal dependence, and
discontinuous shocks can be examined jointly.

The Mixed Fractional Merton Jump Diffusion (MFMJD) model combines standard Brownian motion, fractional Brownian motion, and a compound Poisson jump process within a unified stochastic framework.  The model is as follows:
\begin{equation}
S_t = S_0 \exp\left(\mu t +\sigma W + \nu B_t^{H} + J_t\right).
\end{equation}
where $\mu \in \mathbb{R}$ is the drift parameter, $\sigma^2 $ is the diffusion volatility, $\nu^2 $ is the fractional volatility coefficient, $W$ is a standard Brownian motion, $B_t^H$ is an fBm with Hurst parameter $H \in (1/2,1)$, and $J_t = \sum_{i=1}^{N_t} Z_i$ is a compound Poisson process with intensity $\lambda > 0$, where $N_t \sim \text{Poisson}(\lambda \Delta t)$ and the jumps $\{Z_i\}$ are i.i.d. 
${\mathcal N}( \mu_J,\sigma_J^2)$.

This formulation allows the continuous and discontinuous components of equity-index dynamics to be represented jointly. In particular, the Brownian component captures conventional random fluctuations, the fractional Brownian component introduces temporal dependence governed by the Hurst parameter, and the compound Poisson process accounts for abrupt price movements. The resulting framework provides a basis for investigating
cross-market differences in volatility, dependence, and jump-related risk.

Recently, Agboeke et al. \cite{Agboeke2026} developed a parameter estimation procedure for the MFMJD model using the expectation-maximization algorithm combined with Monte Carlo methods to accommodate unobserved jump counts. Their study established an estimation framework and demonstrated its application to the Finnish equity market. However, the extent to which the estimated stochastic characteristics differ across developed equity markets remains an important empirical question. In particular, the relative contributions of continuous Brownian fluctuations, fractional dependence, and jump-related variation may differ across markets, even when a common stochastic specification is employed.

This study extends the empirical scope of the MFMJD framework through a comparative investigation of three developed equity markets: the OMX Helsinki 25(OMXH25) in Finland, the FTSE100 in the United Kingdom, and the S\&P500 in the United States. Applying a common estimation framework to daily equity-index data permits a systematic comparison of the estimated drift, volatility, Hurst parameter, jump intensity, and jump-size characteristics. Particular attention is given to the decomposition of model-implied return variance into Brownian, fractional Brownian, and jump components, together with the assessment of model fit and estimation stability.

The comparative perspective is especially relevant to Finland, where domestic equity-market developments influence the risk exposures of financial institutions, investment portfolios, and long-term household savings. Examining the Finnish market alongside larger international markets provides a basis for identifying market-specific stochastic characteristics and assessing their potential implications for equity-risk
measurement. Such comparisons are particularly important when investment decisions involve both domestic and international equity exposures.

The principal contribution of this paper is therefore empirical rather than methodological. Building on the estimation procedure of Agboeke et al.
\cite{Agboeke2026}, the study estimates MFMJD parameters from Finland, UK and US market indices, compares the estimated parameters and the relative contributions of the model's stochastic risk components. Additional diagnostic and robustness analyses are used to assess the reliability of the comparative findings.

The remainder of the paper is organized as follows. Section~2 describes the datasets and their preliminary statistical properties. Section~3 presents the MFMJD model and estimation framework. Section~4 reports
the comparative parameter estimates and empirical findings. Section~5 examines the decomposition of model-implied return variance. Section~6 presents model diagnostics and validation results as well as the model selection criteria, while Section~7 discusses the financial and arbitrage implications, and Section~8 concludes the paper.

\section{Data and Preliminary Analysis}

\subsection{Data Description}

The empirical analysis considers three developed equity markets: the OMX Helsinki 25 (OMXH25) in Finland, the FTSE100 in the United Kingdom, and the S\&P500 in the United States. Daily closing index prices covering
January 2021 to June 2025 are employed, with non-trading days excluded. The resulting datasets contain 1171, 1131, and 1149 daily log-return
observations, respectively.

For each market, daily logarithmic returns are computed as
\begin{equation*}
\label{eq:log_returns}
Y_i=\log\left(\frac{S_i}{S_{i-1}}\right),
\qquad i=1,\ldots,n,
\end{equation*}
where $S_i$ denotes the closing index value at trading observation $i$. The analysis adopts $\Delta t=1$ trading interval, consistently with the MFMJD estimation framework.

\subsection{Preliminary Statistical Analysis}

Table~\ref{tab:descriptive_statistics} presents
the descriptive statistics of the daily log
returns for the three markets.

\begin{table}[htbp]
\centering
\caption{Descriptive statistics of daily
logarithmic returns}
\label{tab:descriptive_statistics}
\small
\begin{tabular}{lrrr}
\hline
Statistic & OMXH25 & FTSE100 & S\&P500\\
\hline
Observations & 1171 & 1131 & 1149\\
Mean & -0.000026 & 0.000254 & 0.000439\\
Standard deviation & 0.010016 & 0.008222 & 0.014586\\
Variance & 0.00010032 & 0.00006760 & 0.00021274\\
Minimum & -0.048204 & -0.050799 & -0.061536\\
Maximum & 0.040978 & 0.038391 & 0.114784\\
Skewness & -0.429975 & -0.691721 & 0.067168\\
Excess kurtosis & 2.605813 & 4.909711 & 4.454112\\
Jarque--Bera & 367.3902 & 1226.1536 & 950.6617\\
$p$-value & $1.67\times10^{-80}$
& $5.55\times10^{-267}$
& $3.68\times10^{-207}$\\
\hline
\end{tabular}
\end{table}

The results reveal notable differences in the statistical characteristics of the three markets. The S\&P500 exhibits the highest mean return
and volatility, while the FTSE100 records the lowest return variability. Negative skewness in the OMXH25 and FTSE100 indicates relatively
greater downside asymmetry, whereas the S\&P500 exhibits an approximately symmetric distribution.

All three markets display positive excess kurtosis, indicating heavier tails than the normal distribution. Furthermore, the Jarque--Bera test rejects normality at conventional significance levels for all three return
series. These findings are consistent with established empirical properties of financial returns \cite{Mandelbrot1963,Cont2001}.

The observed non-normality and differences in return dispersion motivate the use of the MFMJD framework, which incorporates Brownian fluctuations, fractional dependence, and discontinuous jumps. However, the descriptive
statistics alone do not establish the presence of jumps or long-range dependence. Their relative contributions are examined through the estimated model parameters and subsequent diagnostic analysis.

\section{MFMJD Model and Estimation Framework}
\subsection{Model Specification}

Following Agboeke et al.~\cite{Agboeke2026}, the MFMJD model described in equation 1 form the basis of this analysis. The stochastic components are assumed mutually independent.

With Reference to Equation (1), Let $X_i=\log S_{t_i}$ denote the logarithmic price at time $t_i=i\Delta t$. The logarithmic returns are defined as
\begin{equation*}
Y_i=X_i-X_{i-1}
=\log\left(\frac{S_{t_i}}{S_{t_{i-1}}}\right).
\end{equation*}

Taking increments of the log-price process yields
\begin{equation*}
Y_i=\mu\Delta t+\sigma\Delta W_i
+\nu\Delta B_i^H+\Delta J_i.
\end{equation*}

Let $N_i\sim\operatorname{Poisson}(\lambda\Delta t)$ denote the unobserved number of jumps in interval $(t_{i-1},t_i]$. Conditional on $N_i$.

Consequently, conditional on the jump-count vector                       $N=(N_1,\ldots,N_n)^\top$, the return vector $Y=(Y_1,\ldots,Y_n)^\top$ follows
\begin{equation*}
Y\mid N\sim\mathcal{N}_n
\left(\mu\Delta t\mathbf{1}+\mu_JN,\Sigma_N\right),
\end{equation*}
where
\begin{equation*}
\Sigma_N=\sigma^2\Delta t I_n
+\nu^2\Gamma_H
+\sigma_J^2\operatorname{diag}(N),
\end{equation*}
and $\Gamma_H$ is the fractional Gaussian noise
covariance matrix with entries
\begin{equation*}
\Gamma_H(i,j)=\frac{(\Delta t)^{2H}}{2}
\left(
|i-j+1|^{2H}-2|i-j|^{2H}
+|i-j-1|^{2H}
\right).
\end{equation*}

The parameter vector is
$\boldsymbol{\theta}
=(\mu,\mu_J,\lambda,\sigma^2,
\nu^2,H,\sigma_J^2)$.
Throughout the empirical analysis, $\Delta t=1$ denotes one trading interval.

\subsection{Parameter Estimation}

The model parameters are estimated using the Monte Carlo expectation-maximization(MCEM) procedure developed in Agboeke et al.~\cite{Agboeke2026}. The unobserved jump counts are treated as latent variables, and the expectation-maximization algorithm \cite{Dempster1977} is implemented using Monte Carlo approximations.

At iteration $r$, the E-step approximates the conditional expectation of the complete-data log-likelihood:
\begin{equation*}
Q(\boldsymbol{\theta}
\mid\boldsymbol{\theta}^{(r)}) =
\mathbb{E}_{\boldsymbol{\theta}^{(r)}}
\left[
\ell_c(\boldsymbol{\theta};
\mathbf{Y},\mathbf{N})
\mid\mathbf{Y}
\right].
\end{equation*}

A Metropolis--Hastings sampler \cite{Metropolis1953,Hastings1970} generates draws from the conditional distribution of the latent jump counts. The M-step then updates the parameter estimates by maximizing the Monte Carlo approximation of the expected complete-data log-likelihood.

The resulting estimates are used to compare the stochastic characteristics of OMXH25, FTSE100, and S\&P500 under a common model specification. Posterior expected jump counts are also obtained as
\begin{equation*}
\label{eq:posterior_jump_mean}
\widehat{N}_i
=
\mathbb{E}
\left[
N_i\mid\mathbf{Y},
\widehat{\boldsymbol{\theta}}
\right],
\end{equation*}
providing a basis for examining relative jump activity across markets.

Detailed derivations, algorithmic implementation, and theoretical properties of the estimation procedure are provided in Agboeke et al.~\cite{Agboeke2026} and are not repeated here.

\section{Comparative Empirical Results}
\label{sec:empirical_results}

The MFMJD framework enables simultaneous modeling of continuous diffusion risk, long-range dependence, and discontinuous jump dynamics. This section compares the empirical estimates obtained for OMXH25, FTSE100, and S\&P500 and examines their implications for persistence, roughness, and semimartingale behavior. Table~\ref{tab:parameter_estimates}
presents the estimated parameters, expected numbers of jumps, and posterior jump counts for each market.

\begin{table}[htbp]
\centering
\caption{Comparative MFMJD parameter estimates for the three equity markets}
\label{tab:parameter_estimates}
\small
\begin{tabular}{lccc}
\hline
Parameter & OMXH25 & FTSE100 & S\&P500\\
\hline
$\mu$ & 0.00003533 & 0.00033093 & 0.00053697\\
$\mu_J$ & 0.00039735 & -0.00048968 & -0.00047471\\
$\lambda$ & 0.095593 & 0.080718 & 0.099556\\
$\sigma^2$ & 0.00023192 & 0.00008022 & 0.00045963\\
$\nu^2$ & 0.00018642 & 0.00003504 & 0.00029624\\
$H$ & 0.784125 & 0.772010 & 0.661500\\
$\sigma_J^2$ & 0.00031977 & 0.00011064 & 0.00051344\\
Posterior jump count & 63 & 48 & 65\\
\hline
\end{tabular}
\end{table}

\subsection*{Long Memory and Persistence}

The fractional component of the MFMJD model allows the identification of long-range dependence through the Hurst exponent $H$. All estimated Hurst exponents exceed the random-walk benchmark of $H=0.5$, providing evidence of persistent market dynamics. 
Positive and negative market movements tend to persist over time, implying that information arrivals continue to influence future price evolution beyond short horizons. The strongest persistence is observed in OMXH25, followed closely by FTSE100, while S\&P500 displays comparatively weaker but still statistically significant long-memory characteristics. These findings suggest that market dynamics cannot be fully explained by standard Brownian motion assumptions alone.

\subsection*{Market Roughness and Path Characteristics}

The Hurst exponent also provides information regarding the roughness of asset-price trajectories. While higher values of $H$ indicate smoother and more persistent paths, lower values correspond to rougher dynamics and weaker dependence. Accordingly, the S\&P500 exhibits the roughest trajectories among the three markets, while OMXH25 displays the smoothest behavior. The FTSE100 occupies an intermediate position. These findings are consistent with \cite{gatheral2018volatility,bayer2016pricing} where rougher paths are associated with more irregular information assimilation and increased short-term market complexity. The results therefore reveal a continuum of market behavior ranging from highly persistent and comparatively smooth dynamics in Finland to rougher dynamics in the United States.

\subsection*{Semimartingale Structure and Arbitrage Considerations} Cheridito in \cite{cheridito2001mixed} showed that mixed fractional Brownian motion becomes equivalent to a semimartingale when \[ H>\frac{3}{4}. \] The estimated Hurst exponents indicate that \[ H_{OMXH25}=0.7841>\frac{3}{4}, \] \[ H_{FTSE100}=0.7720>\frac{3}{4}, \] while \[ H_{S\&P500}=0.6615<\frac{3}{4}. \] These results suggest that the OMXH25 and FTSE100 markets operate within a semimartingale-compatible region, whereas the S\&P500 exhibits stronger non-semimartingale characteristics and comparatively rougher dependence structures. 

From a financial perspective, semimartingale-compatible dynamics preserve the theoretical foundations of arbitrage-free pricing and stochastic integration. Consequently, the Finnish and UK markets appear more consistent with conventional no-arbitrage valuation frameworks under the estimated specification.
\subsection*{Market Shocks and Jump Behaviour}

Jump intensity ($\lambda$) measures the frequency of discontinuous information arrivals, whereas jump variance quantifies the magnitude of such shocks.
The S\&P500 exhibits the highest shock arrival rate, followed closely by OMXH25. The FTSE100 displays relatively lower shock intensity. These findings imply that the US market experiences more frequent abrupt repricing episodes associated with unexpected information arrivals. Furthermore, higher jump variances indicate that shocks in the S\&P500 are both more frequent and more severe than those observed in the European markets.

\subsection*{Market Trajectories and Identified Jumps}

\begin{figure}[H]
\centering
\includegraphics[width=0.9\linewidth]
{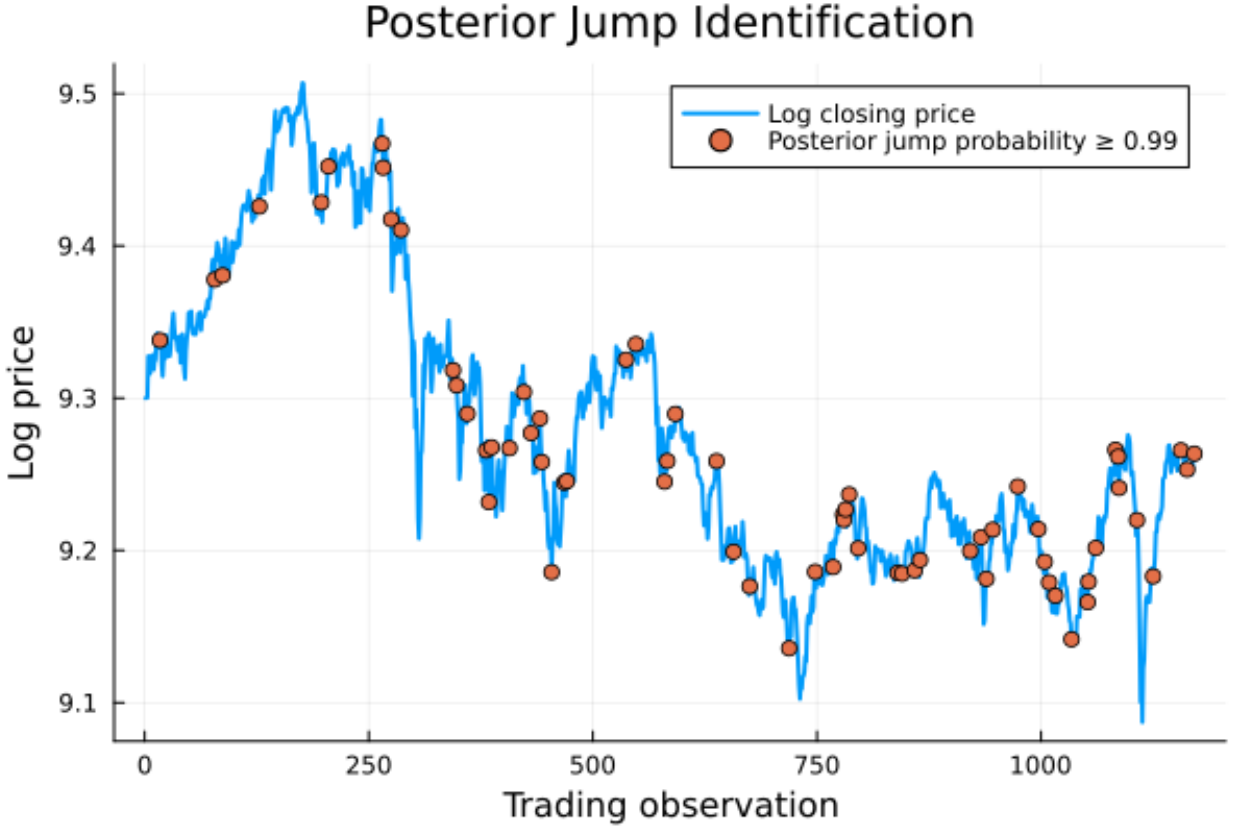}
\caption{OMXH25 price trajectory with
identified jump locations.}
\label{fig:OMXH}
\end{figure}

\begin{figure}[H]
\centering
\includegraphics[width=0.9\linewidth]
{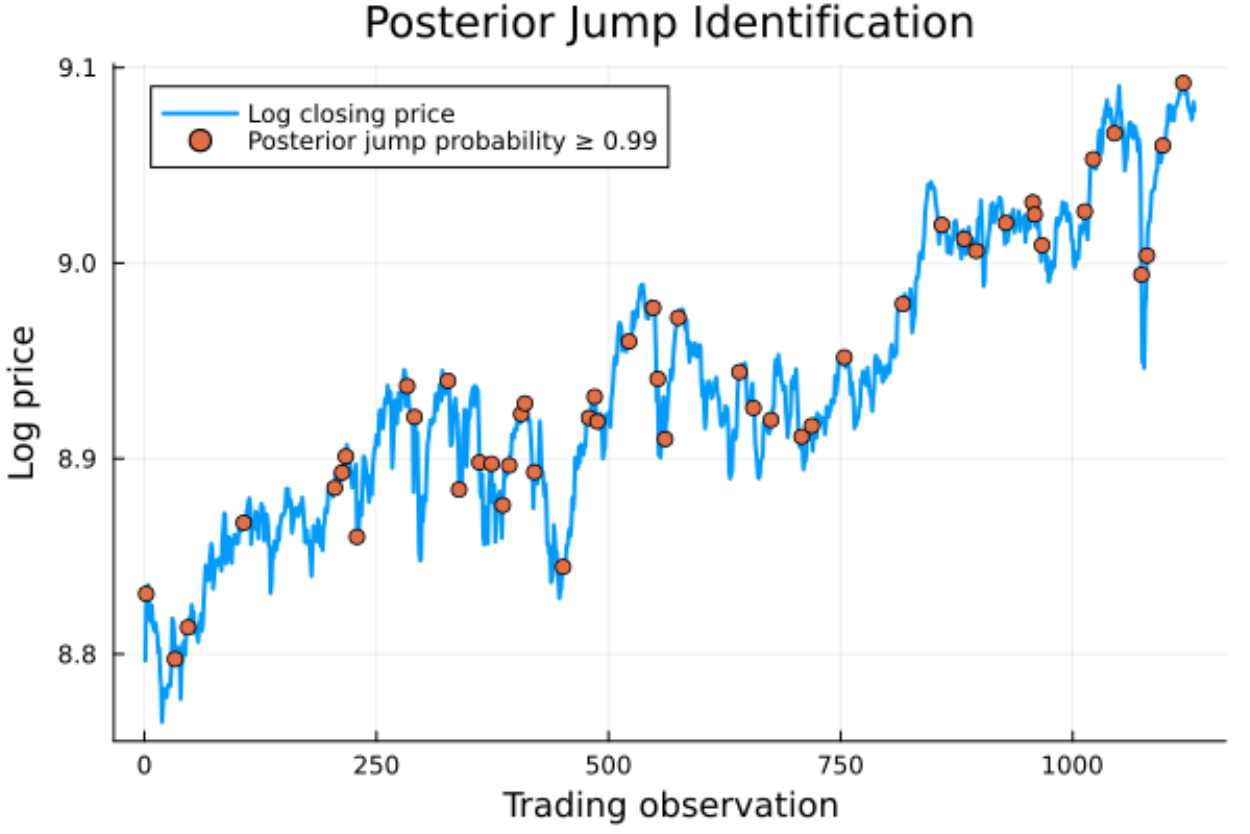}
\caption{FTSE100 price trajectory with
identified jump locations.}
\label{fig:FTSE100}
\end{figure}

\begin{figure}[H]
\centering
\includegraphics[width=0.9\linewidth]
{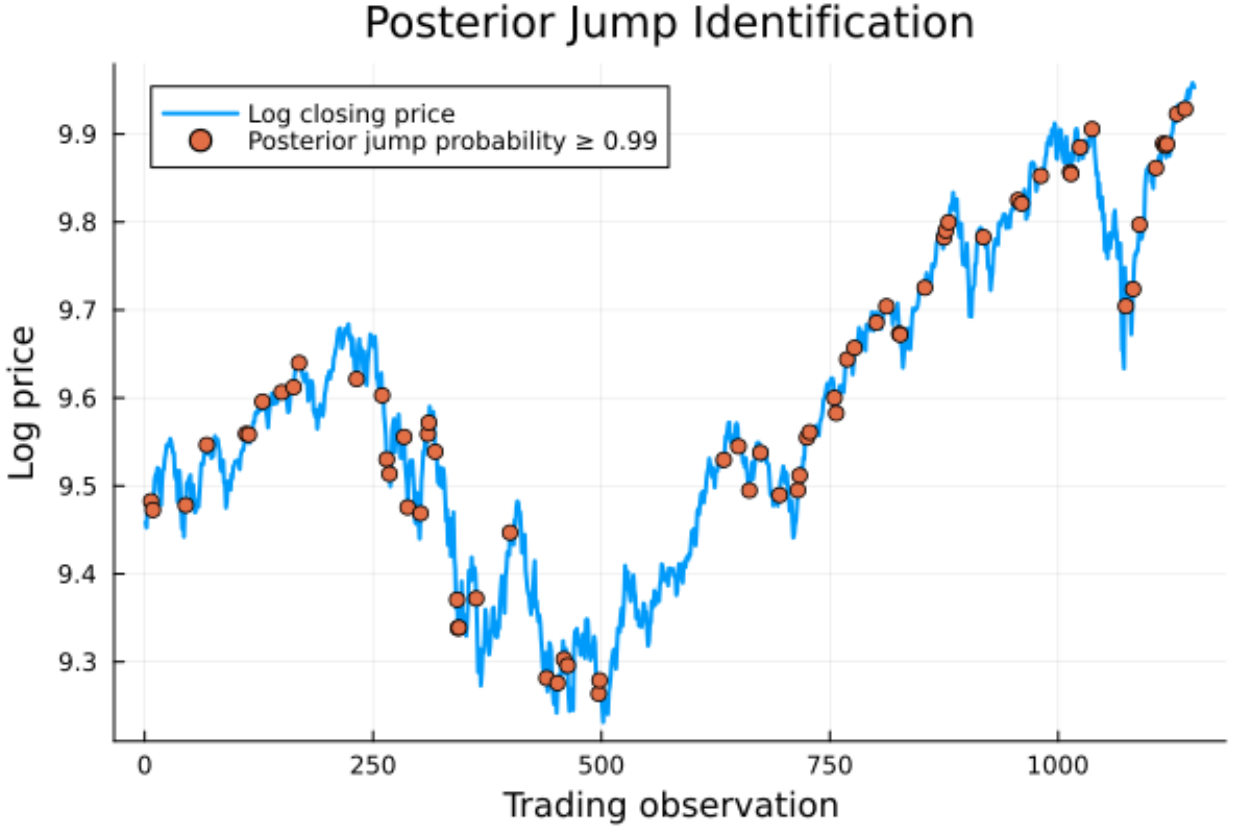}
\caption{S\&P500 price trajectory with
identified jump locations.}
\label{fig:SP500}
\end{figure}

Figures~\ref{fig:OMXH}, \ref{fig:FTSE100},
and \ref{fig:SP500} present the observed
equity-index trajectories with identified
jump locations for the three markets.

\subsection*{Cross-Market Jump Coincidences and Economic Interpretation}

\begin{figure}[H]
    \centering
    \makebox[\textwidth][c]{%
        \includegraphics[width=1.2\textwidth]
        {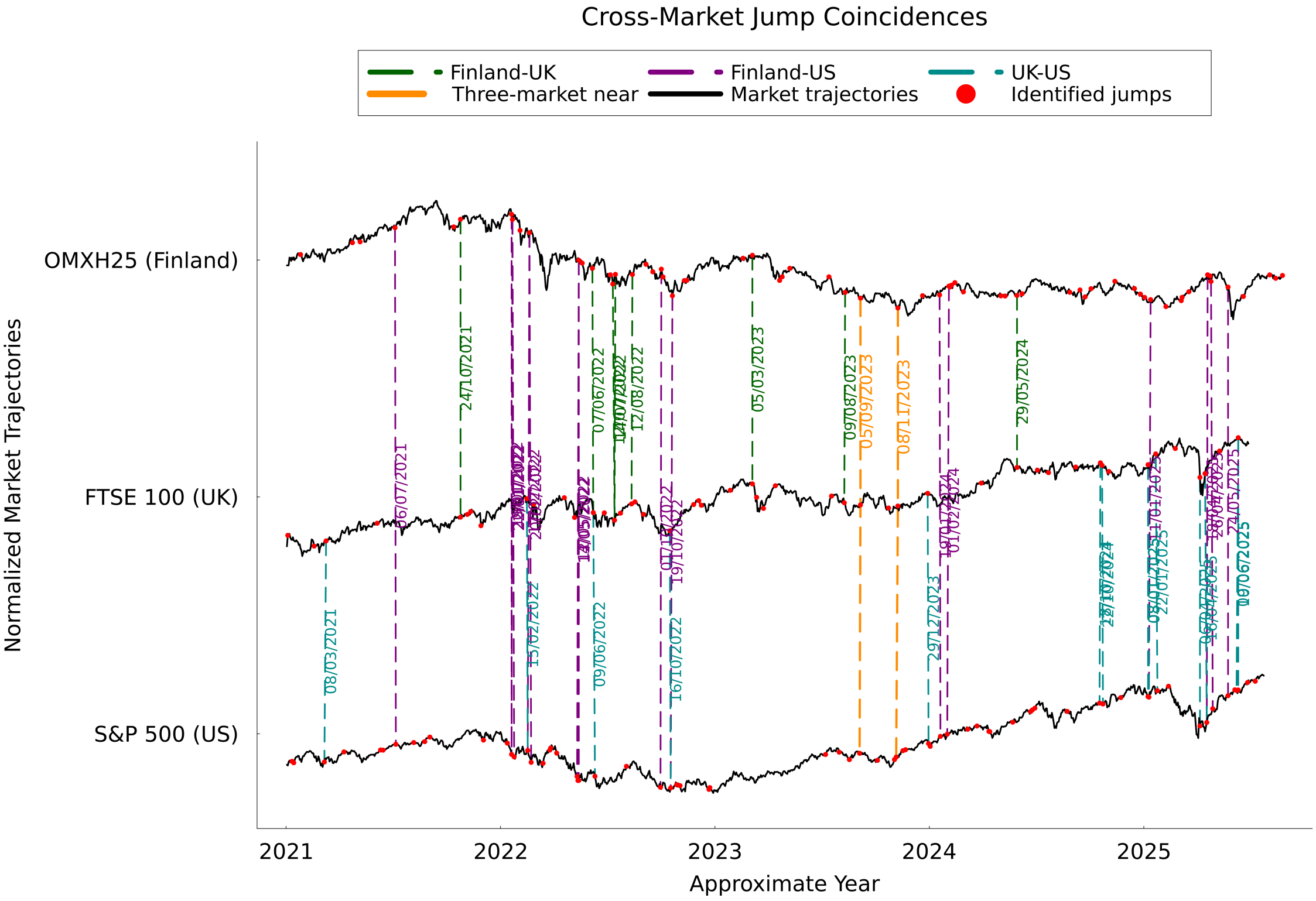}
    }
    \caption{Cross-market jump coincidences across the
    OMXH25, FTSE100, and S\&P500 equity markets.}
    \label{fig:cross_market_jumps}
\end{figure}

The comparative jump analysis identifies 41 matched jump connections across the three equity markets, comprising 8 Finland--UK, 17 Finland--US, 14 UK--US, and 2 three-market 
connections. Using a maximum tolerance of two trading observations, near-coincidences account for 78.05\% of the reported connections, while exact coincidences account 
for 21.95\%. Figure~\ref{fig:cross_market_jumps} illustrates the temporal distribution of the identified jumps and their cross-market connections.

The two three-market near-coincidences occur around September and November 2023, broadly corresponding to major global economic and monetary policy developments. 
On 5th September 2023, Saudi Arabia and Russia announced the extension of their voluntary oil supply reductions through December 2023, amounting to one million and 300,000 barrels per day, respectively. Brent crude oil prices subsequently exceeded USD~90 per barrel \cite{Reuters2023Oil}, intensifying concerns about persistent inflation, higher interest rates, and rising production costs. The November episode may be associated with the US Federal Reserve and Bank of England decisions to reverse their interest rates on 1st and 2nd November 2023, respectively \cite{FederalReserve2023,BankofEngland2023}, alongside weak US employment data released on 3rd November 2023 \cite{BLS2023}.

Several pairwise coincidences also broadly correspond to major international developments. In particular, the Finland--US and UK--US connections in October 2022 may be associated with the reversal of the UK's fiscal policy on 17 October 2022, which contributed to a recovery in international financial markets \cite{Culp2022Fiscal}. Similarly, the February 2022 coincidences occurred amid escalating geopolitical tensions preceding Russia-Ukraine conflict on 24 February 2022 \cite{Shankar2022Ukraine,Culp2022Ukraine}.
These Findings shows that rather than operating independently, the three markets exhibit interconnected responses to major economic and geopolitical events.

\section{Risk Attribution Analysis}

The MFMJD framework enables total market uncertainty to be decomposed into three distinct sources of risk: 
\cite{mandelbrot1968fractional,cheridito2001mixed} 
and compound Poisson processes 
\cite{merton1976option,serfozo2009basics}, 
the unconditional return variance, under the independence 
assumptions in Section~3, is given by
\begin{equation*}
V_{\mathrm{total}} =
\underbrace{\sigma^2\Delta t}_{V_B}
+\underbrace{\nu^2(\Delta t)^{2H}}_{V_F}
+\underbrace{\lambda\Delta t
(\sigma_J^2+\mu_J^2)}_{V_J},
\end{equation*}
where $V_B$, $V_F$, and $V_J$ represent the Brownian, 
fractional, and jump variance components, respectively.

The percentage contribution of each component is 
calculated as
\begin{equation*}
C_k=\frac{V_k}{V_{\mathrm{total}}}\times100,
\qquad k\in\{B,F,J\}.
\end{equation*}

For daily observations with $\Delta t=1$, the fractional variance reduces to $\nu^2$. Although the Hurst parameter does not explicitly affect the unit-time marginal variance, it governs dependence structure and the scaling of fractional variance over longer investment horizons.

Using the estimated parameters in Table~\ref{tab:parameter_estimates}
and $\Delta t=1$, the resulting contributions are presented in
Table~\ref{tab:risk_decomposition}.

\begin{table}[H]
\centering
\caption{Percentage contributions to
model-implied return variance}
\label{tab:risk_decomposition}
\begin{tabular}{lccc}
\hline
Risk component & OMXH25 & FTSE100 & S\&P500\\
\hline
Brownian (\%) & 51.66 & 64.58 & 56.95\\
Fractional (\%) & 41.53 & 28.21 & 36.71\\
Jump (\%) & 6.81 & 7.21 & 6.34\\
\hline
Total (\%) & 100.00 & 100.00 & 100.00\\
\hline
\end{tabular}
\end{table}

\subsection*{Diffusion Risk}

Diffusion risk represents continuous market fluctuations generated by ordinary information flow and day-to-day trading activity. Across all three markets, diffusion risk remains the largest contributor to total variance, highlighting the continuing importance of continuous stochastic fluctuations in equity-price dynamics.

\subsection*{Long-Memory Risk}
Long-memory risk reflects persistent dependence structures captured by the fractional component of the model. The results indicate that persistence contributes substantially to total uncertainty, particularly in OMXH25 and S\&P500. Consequently, long-memory effects represent an economically meaningful source of risk rather than a negligible statistical correction. Markets characterized by stronger persistence may retain the effects of shocks for longer periods, amplifying the duration of market dislocations.

\subsection*{Shock Risk}
Shock risk captures the contribution of discontinuous jump events to total uncertainty. Although jump risk constitutes a smaller proportion of variance than diffusion risk, it is disproportionately responsible for extreme losses, tail events, and periods of financial instability. The results therefore emphasize the importance of incorporating jump dynamics when modeling downside risk.

Overall, these findings suggest that the fitted MFMJD model attributes a greater relative share of return variance to fractional fluctuations in the Finnish market, while Brownian fluctuations dominate more strongly in the UK market. The US market exhibits an intermediate composition of continuous risk components.

\begin{figure}[H]
\centering
\includegraphics[width=0.9\linewidth]
{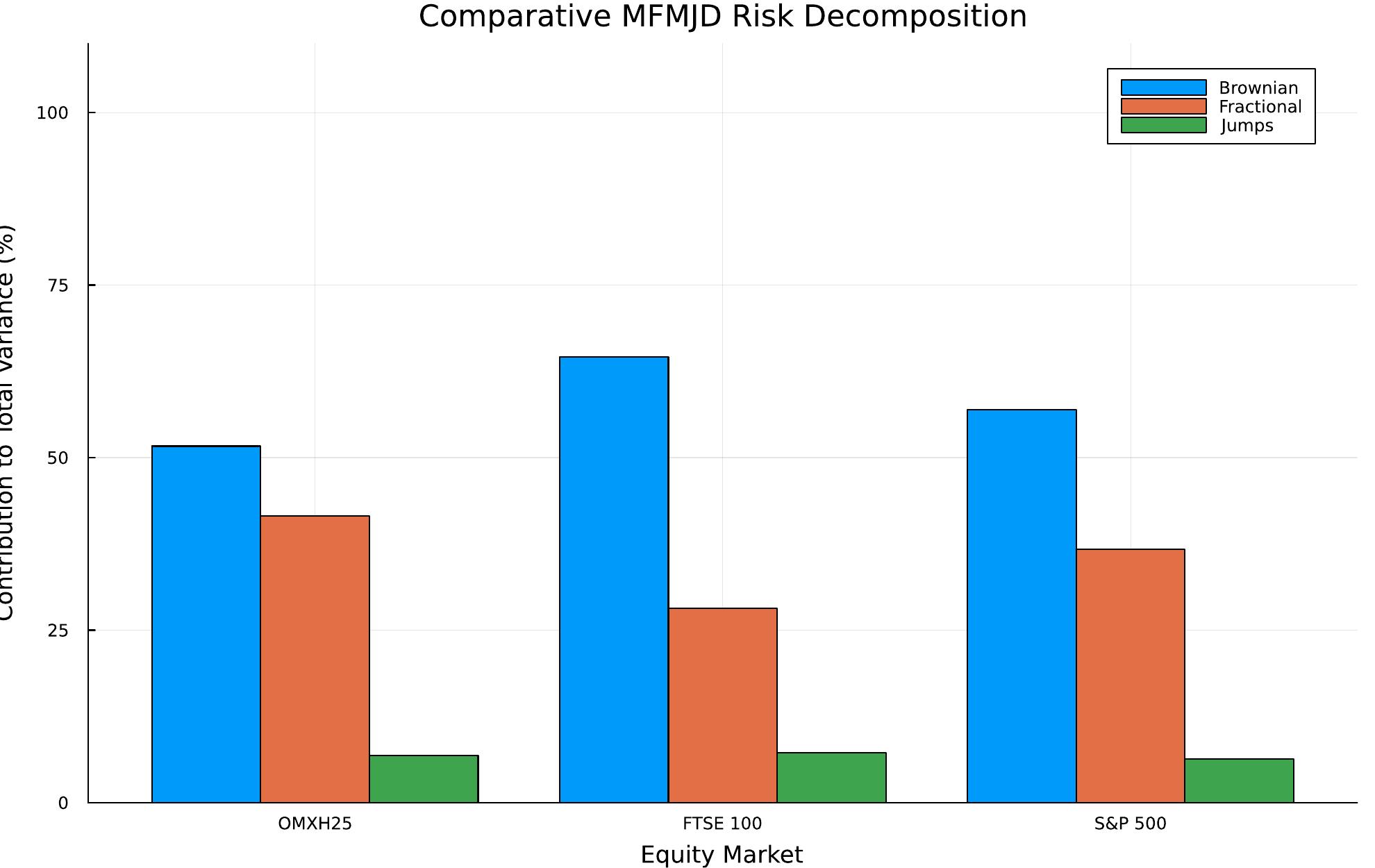}
\caption{Comparative decomposition of
model-implied return variance across
the three equity markets.}
\label{fig:risk_decomposition}
\end{figure}

Figure~\ref{fig:risk_decomposition}
illustrates the comparative contributions
of the three risk components.

\section{Empirical Model Validation}

The empirical adequacy of the fitted MFMJD model is assessed through trajectory and residual diagnostics, distributional and dependence validation, and comparative information criteria.

\subsection{Trajectory Fit and Residual Analysis}

\begin{figure}[H]
\centering

\includegraphics[width=0.85\textwidth]{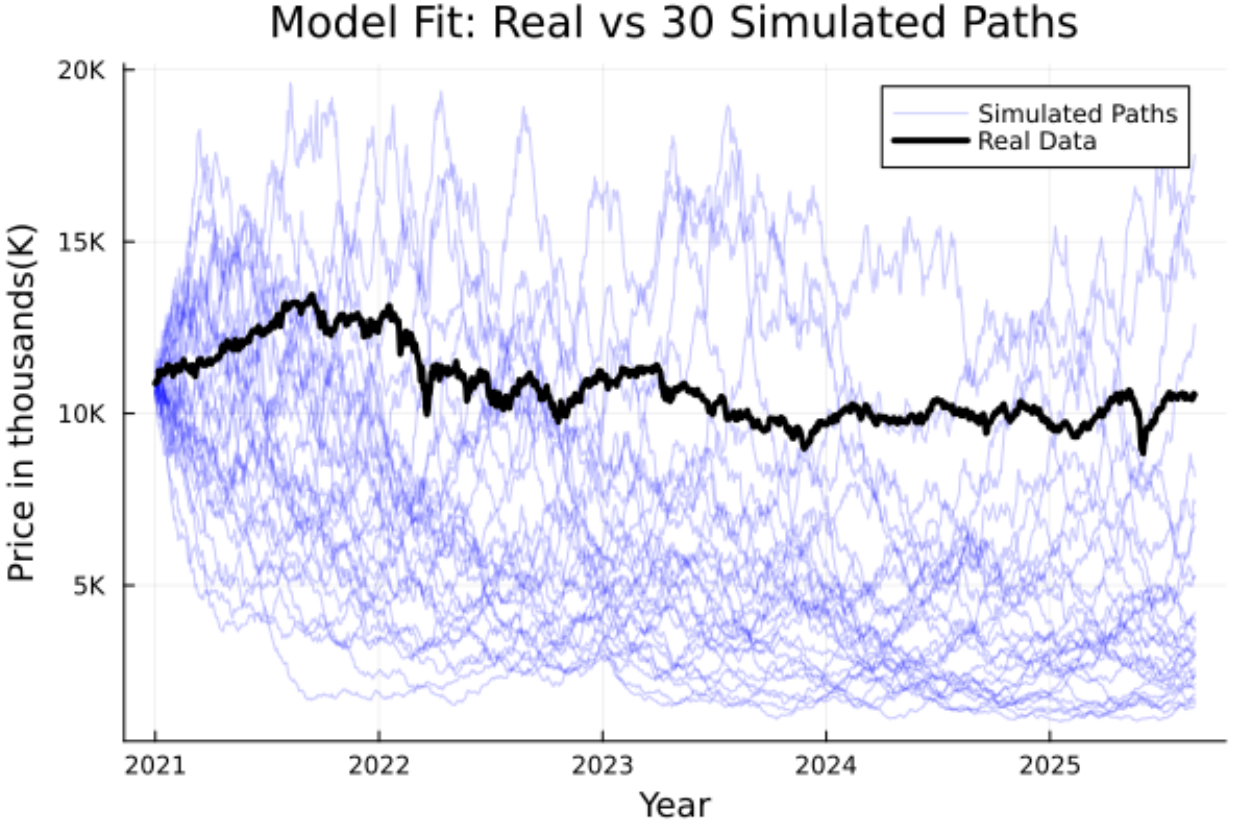}

\par\vspace{0.3cm}

\includegraphics[width=0.85\textwidth]{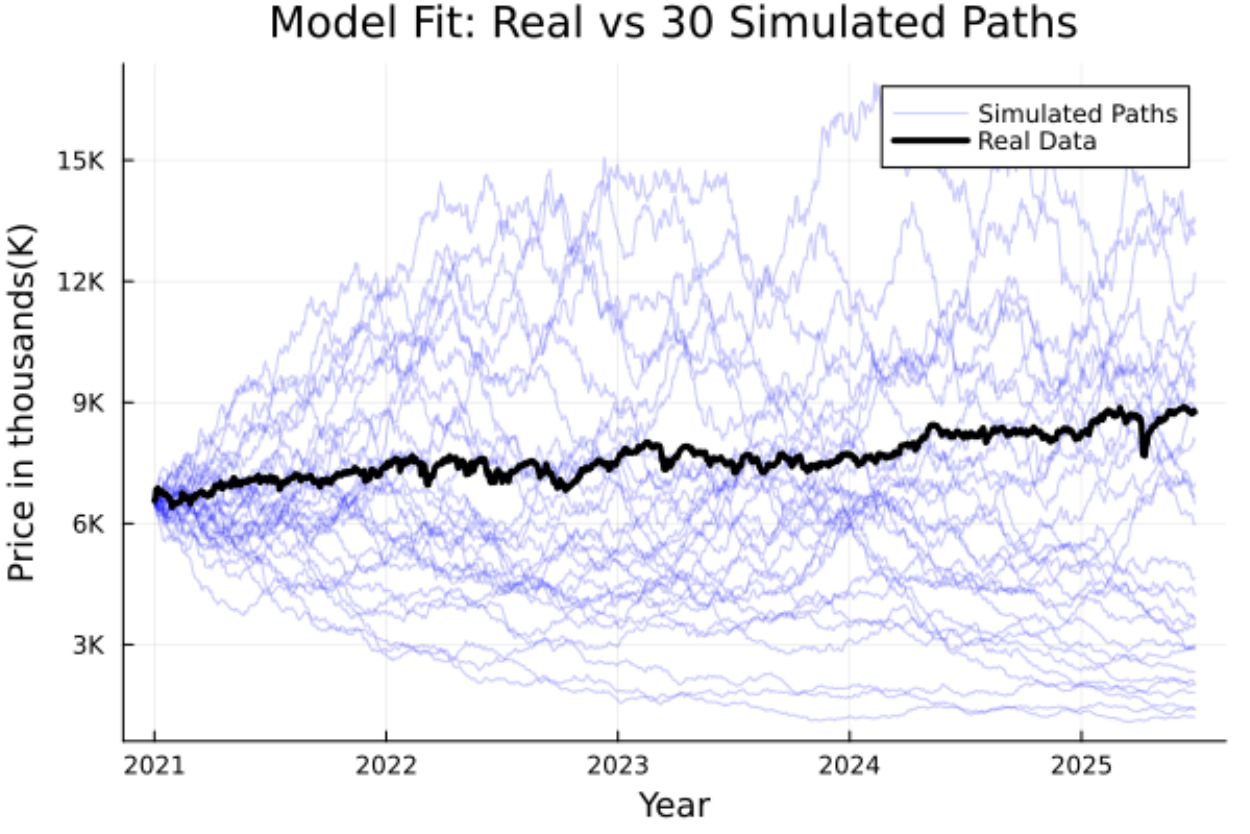}

\par\vspace{0.3cm}

\includegraphics[width=0.85\textwidth]{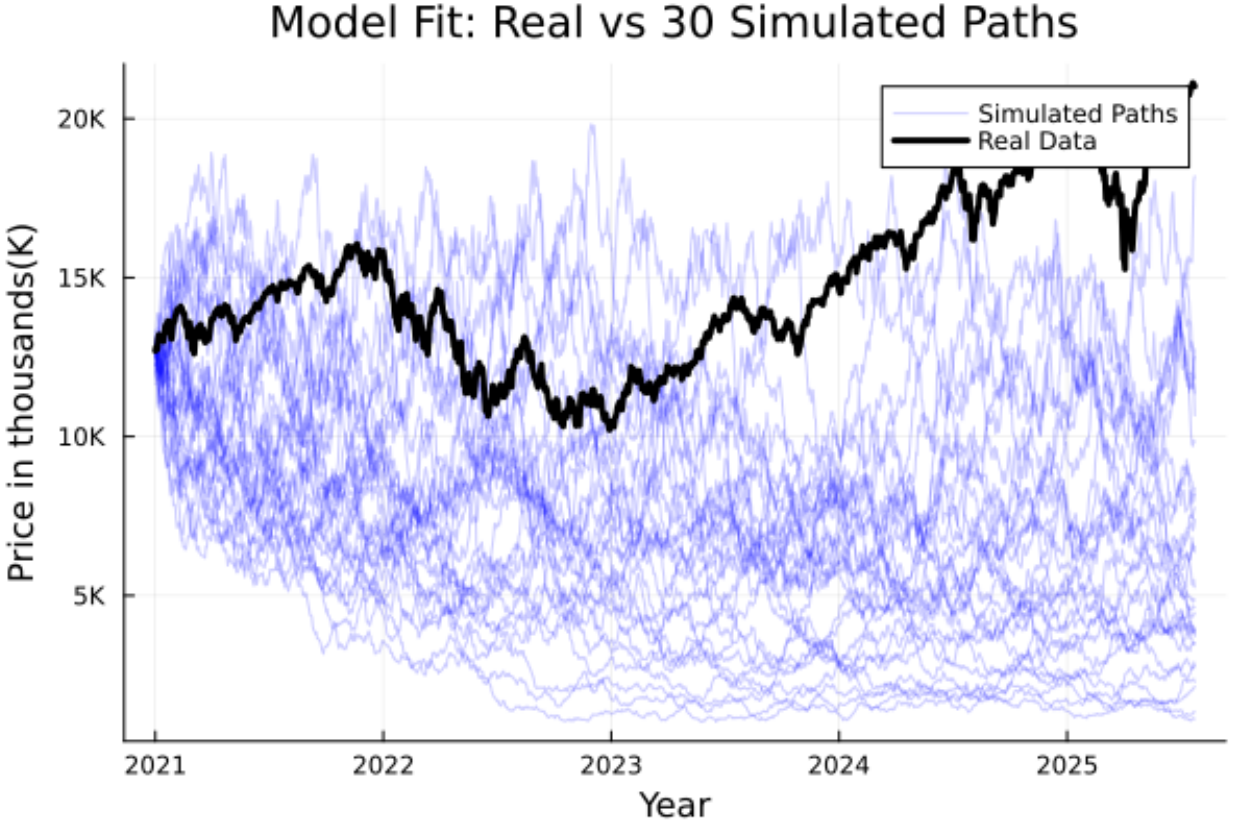}

\caption{Observed and simulated price trajectories
for the OMXH25, FTSE100, and S\&P500 under
the fitted MFMJD model.}

\label{fig:model_fit}
\end{figure}

The trajectory fit of the MFMJD model is assessed
by comparing observed market prices with simulated
price trajectories, as illustrated in
Figure~\ref{fig:model_fit}.

Let $S_i$ denote the observed price and
$\overline{S}_i=M^{-1}\sum_{m=1}^{M}S_i^{(m)}$
the mean simulated price. The approximation
residuals are defined as
\[
e_i=S_i-\overline{S}_i.
\]

The trajectory approximation accuracy is
quantified using Mean square Error(MSE), Root mean Square Error(RMSE) and Normalized Root Mean Squared Error (NRMSE) given by: 
\begin{align*}
\mathrm{MSE}
&=\frac{1}{n}\sum_{i=1}^{n}e_i^2,\\
\mathrm{RMSE}
&=\sqrt{\mathrm{MSE}},\\
\mathrm{NRMSE}
&=\frac{\mathrm{RMSE}}
{\max_i S_i-\min_i S_i}\times100\%.
\end{align*}
The NRMSE facilitates cross-market comparisons
by accounting for differences in price scales.

\begin{table}[H]
\centering
\caption{Trajectory fit diagnostics across equity
markets.}
\label{tab:trajectory_validation}
\begin{tabular}{lccc}
\hline
Market & MSE & RMSE & NRMSE (\%) \\
\hline
OMXH25
& $4.05859\times10^{4}$ & 201.46 & 4.37 \\
FTSE100
& $4.00071\times10^{3}$ & 63.25 & 2.55 \\
S\&P500
& $1.04611\times10^{5}$ & 323.44 & 2.96 \\
\hline
\end{tabular}
\end{table}

As shown in Table~\ref{tab:trajectory_validation},
the normalized approximation errors range from
$2.55\%$ to $4.37\%$. The FTSE100 exhibits the
lowest relative trajectory error, followed by
the S\&P500 and OMXH25.

\begin{figure}[H]
\centering

\includegraphics[width=0.85\textwidth]{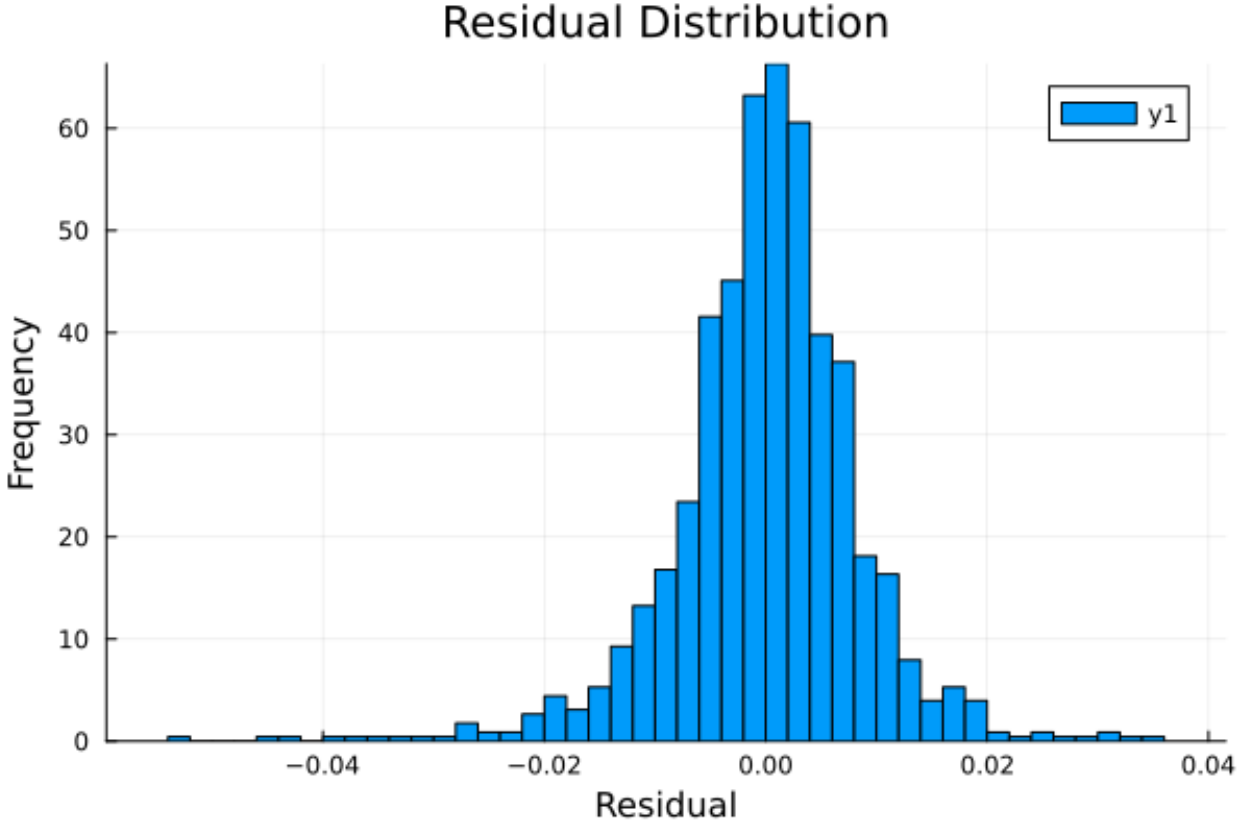}

\par\vspace{0.3cm}

\includegraphics[width=0.85\textwidth]{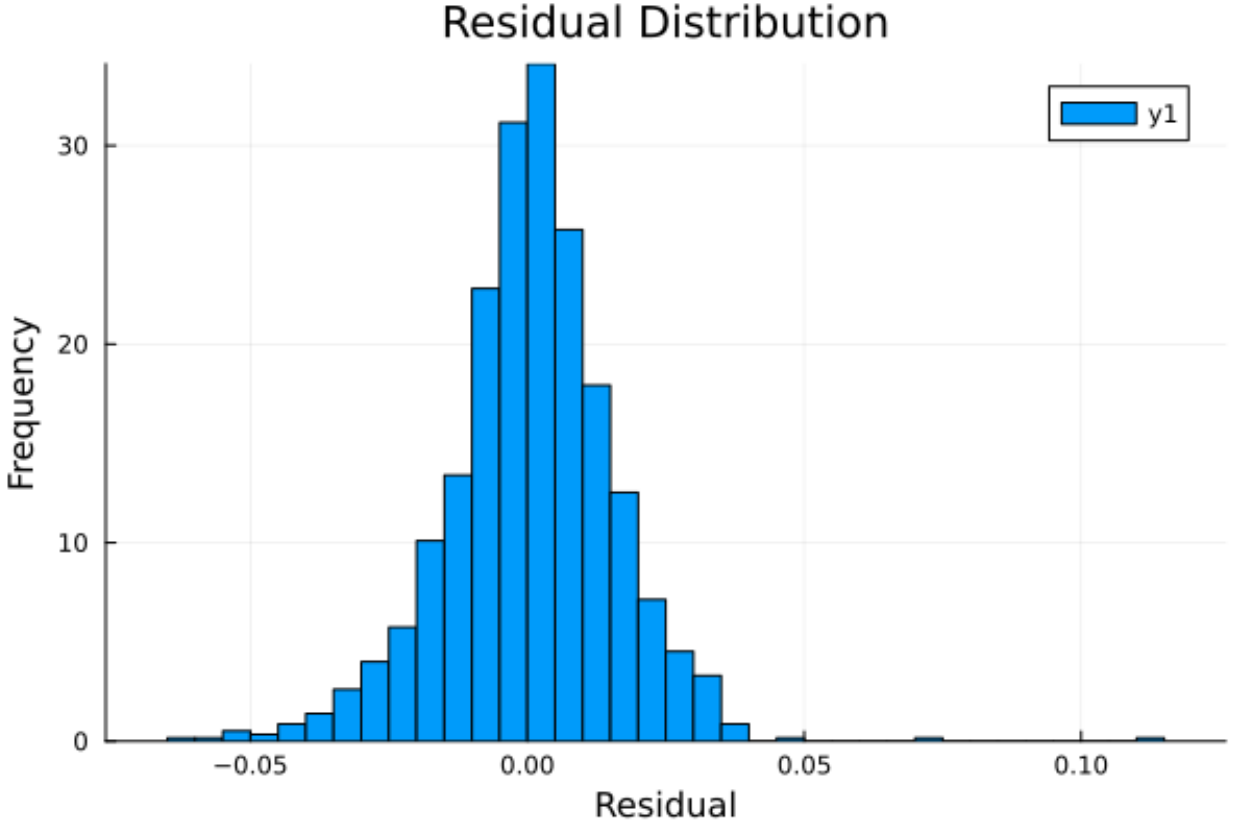}

\par\vspace{0.3cm}

\includegraphics[width=0.85\textwidth]{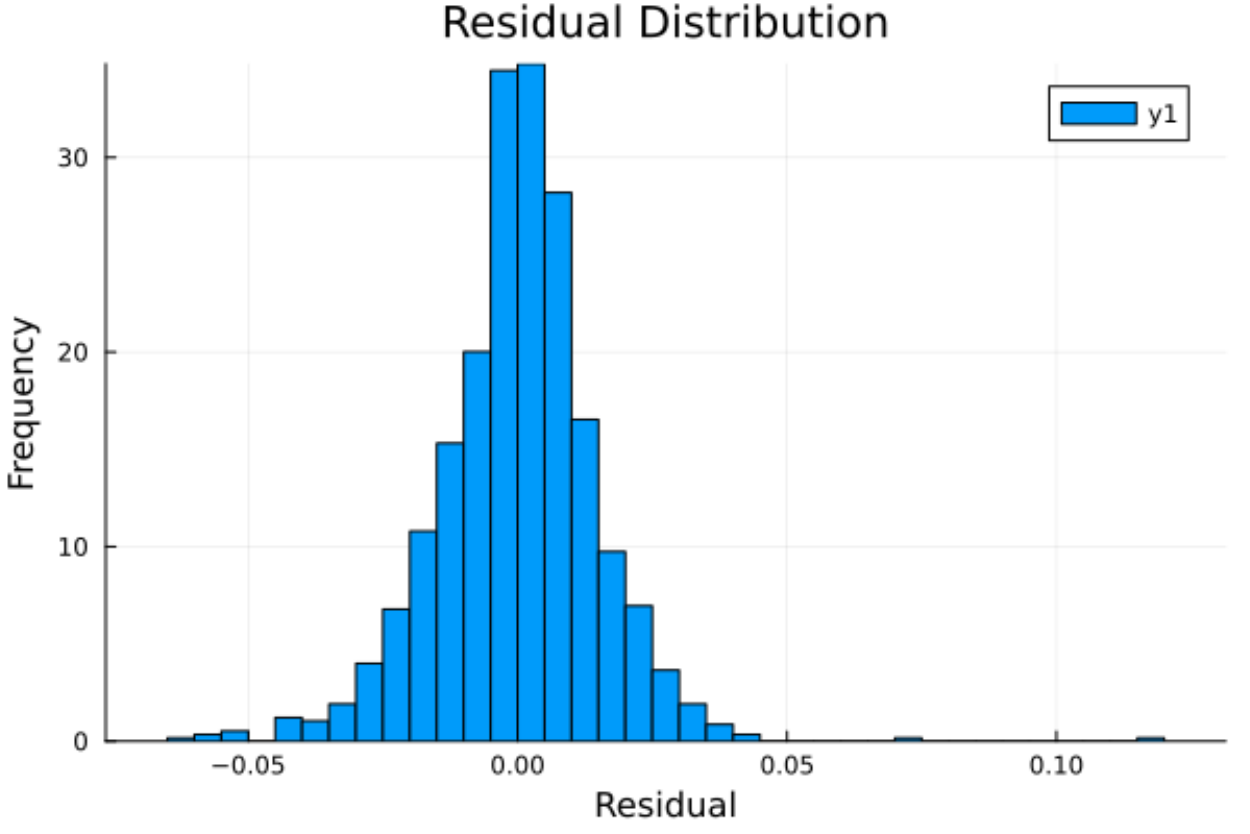}

\caption{Residual distributions for the OMXH25,
FTSE 100, and S\&P 500.}

\label{fig:residual_analysis}
\end{figure}

Residual analysis complements these diagnostics
by examining systematic deviations, dispersion,
and asymmetry in the approximation errors.
Figure~\ref{fig:residual_analysis} presents the
residual trajectories and their empirical
distributions across the three markets.

Together, the trajectory fit and residual
diagnostics provide complementary assessments
of the model's ability to approximate observed
price movements. 

\subsection{Distributional and Dependence Validation}

The distributional adequacy of the fitted model is
evaluated using 1,000 simulated return series of the
same length as the observed series. The empirical
mean, variance, skewness, excess kurtosis, and
Value-at-Risk (VaR) are compared with their simulated
counterparts. Following \cite{Jorion2007}, downside
risk is measured by
\[
\mathrm{VaR}_{\alpha}=-Q_{1-\alpha}(Y),
\qquad \alpha\in\{0.95,0.99\},
\]
where $Q_p$ denotes the empirical quantile of order $p$.

Temporal dependence is assessed using detrended
fluctuation analysis (DFA) \cite{Peng1994,Kantelhardt2001}. The scaling exponent $h$ is estimated from
\[
F(s)\propto s^h,
\]
where $F(s)$ denotes the detrended fluctuation function
at window size $s$. Linear detrending is performed
over 15 logarithmically spaced window sizes ranging
from 10 observations to approximately one-quarter
of the sample length.

Unlike the model parameter $H$, which characterizes
the latent fractional Brownian component, the DFA
exponent measures the empirical scaling behaviour
of the complete return process.

For each statistic $T$, the simulated mean and
$95\%$ simulation reference interval are given by
\[
\overline{T}_{\mathrm{sim}}
=\frac{1}{M}\sum_{m=1}^{M}T^{(m)},
\]
and
\[
\mathcal{I}_{0.95}(T)=
\left[
Q_{0.025}\bigl(\{T^{(m)}\}_{m=1}^{M}\bigr),
Q_{0.975}\bigl(\{T^{(m)}\}_{m=1}^{M}\bigr)
\right],
\]
respectively, where $M=1000$. An observed statistic
within its corresponding interval indicates
consistency with the fitted model for the
characteristic under investigation.

\begin{table}[H]
\centering
\caption{Distributional and dependence validation
of the fitted MFMJD model.}
\label{tab:distribution_validation}
\vspace{0.3cm}
\scriptsize
\setlength{\tabcolsep}{3.5pt}
\renewcommand{\arraystretch}{1.1}
\begin{tabular}{lrrrrc}
\hline
Statistic & Observed & Sim. mean &
Lower 95\% & Upper 95\% & Within \\
\hline
\multicolumn{6}{l}{\textbf{Panel A: OMXH25}} \\
\hline

Mean
& $-2.5972\times10^{-5}$
& $-2.1862\times10^{-5}$
& -0.006275 & 0.005595 & Yes \\

Variance
& $1.00319\times10^{-4}$
& $2.40634\times10^{-4}$
& $1.00127\times10^{-4}$
& $2.85976\times10^{-4}$ & Yes \\

Skewness
& -0.429975 & -0.354086
& -0.451565 & 0.155507 & Yes \\

Excess kurtosis
& 2.605810 & 2.137640
& -0.188346 & 2.737270 & Yes \\

VaR 95\%
& 0.015625 & 0.018321
& 0.015542 & 0.028136 & Yes \\

VaR 99\%
& 0.029479 & 0.031872
& 0.028834 & 0.036650 & Yes \\

DFA exponent
& 0.607828 & 0.673767
& 0.575628 & 0.764200 & Yes \\

\hline
\multicolumn{6}{l}{\textbf{Panel B: FTSE100}} \\
\hline

Mean
& 0.000254 & 0.000309
& -0.002083 & 0.002581 & Yes \\

Variance
& $6.75982\times10^{-5}$
& $5.82258\times10^{-5}$
& $4.20370\times10^{-5}$
& $1.03564\times10^{-4}$ & Yes \\

Skewness
& -0.691721 & -0.411205
& -0.486784 & 0.106385 & No \\

Excess kurtosis
& 4.909710 & 3.190341
& 2.174347 & 4.929830 & Yes \\

VaR 95\%
& 0.012687 & 0.013786
& 0.011995 & 0.020465 & Yes \\

VaR 99\%
& 0.025902 & 0.025570
& 0.022196 & 0.028895 & Yes \\

DFA exponent
& 0.569940 & 0.625331
& 0.537260 & 0.720961 & Yes \\

\hline
\multicolumn{6}{l}{\textbf{Panel C: S\&P500}} \\
\hline

Mean
& 0.000439 & 0.000303
& -0.002219 & 0.002641 & Yes \\

Variance
& $2.12745\times10^{-4}$
& $2.22693\times10^{-4}$
& $2.11571\times10^{-4}$
& $2.33468\times10^{-4}$ & Yes \\

Skewness
& 0.067168 & -0.009673
& -0.193042 & 0.168774 & Yes \\

Excess kurtosis
& 4.454110 & 3.185388
& 3.126024 & 4.721583 & Yes \\

VaR 95\%
& 0.024969 & 0.027812
& 0.021070 & 0.028615 & Yes \\

VaR 99\%
& 0.040252 & 0.045581
& 0.042100 & 0.049019 & No \\

DFA exponent
& 0.550397 & 0.625338
& 0.529786 & 0.720229 & Yes \\

\hline
\end{tabular}

\vspace{2mm}
\begin{minipage}{0.96\linewidth}
\footnotesize
\textit{Note:} VaR is expressed in daily log-return
units. The reference intervals are conditional on
the fitted parameters and exclude parameter
estimation uncertainty.
\end{minipage}
\end{table}

Table~\ref{tab:distribution_validation} shows that
19 of the 21 observed statistics fall within their
respective simulation reference intervals, yielding
a descriptive coverage of $90.48\%$. All seven
statistics for the OMXH25 are consistent with the
reference intervals.
For the FTSE100, the model underrepresents negative
skewness, while for the S\&P500, it overestimates
downside risk at the $99\%$ VaR level.

The observed DFA exponents lie within the simulation
reference intervals across all three markets.
The OMXH25 exhibits the highest empirical scaling
exponent ($0.6078$), followed by the FTSE100
($0.5699$) and S\&P500 ($0.5504$), suggesting
stronger persistence in Finnish equity returns
over the investigated scales.

Overall, the empirical validation demonstrates that the MFMJD framework accurately captures persistence, roughness, semimartingale-related behavior, jump dynamics, and tail risk across all three markets. The combined evidence supports the use of the MFMJD model as a comprehensive framework for modeling developed equity markets.

\subsection{Comparative Model Adequacy}

The empirical contribution of the jump component
is assessed by comparing the MFMJD model with the
mixed fractional Brownian motion (MFBM) benchmark
using the Akaike information criterion
\cite{Akaike1974} and Bayesian information criterion
\cite{Schwarz1978}, defined respectively as
\[
\mathrm{AIC}
=-2\ell(\widehat{\boldsymbol{\theta}})+2k,
\]
\[
\mathrm{BIC}
=-2\ell(\widehat{\boldsymbol{\theta}})+k\log n,
\]
where $\ell(\widehat{\boldsymbol{\theta}})$ denotes
the observed-data log-likelihood evaluated at the
estimated parameters, $k$ is the number of estimated
parameters, and $n$ is the sample size.
The MFMJD and MFBM models contain seven and four
parameters, respectively.

\begin{table}[H]
\centering
\caption{Comparative model selection across equity markets.}
\label{tab:model_comparison}
\small
\begin{tabular}{llrrr}
\hline
Market & Model & Log-likelihood & AIC & BIC \\
\hline
OMXH25
& MFBM  & 3729.71 & -7451.43 & -7431.16 \\
& MFMJD & 3811.52 & -7609.04 & -7573.58 \\
\hline
FTSE100
& MFBM  & 3825.57 & -7643.14 & -7623.02 \\
& MFMJD & 3915.85 & -7817.71 & -7782.49 \\
\hline
S\&P500
& MFBM  & 3227.78 & -6447.56 & -6427.37 \\
& MFMJD & 3244.08 & -6474.17 & -6438.84 \\
\hline
\end{tabular}
\end{table}

Both information criteria favour the MFMJD model across all three markets, indicating that the improvement in likelihood outweighs the penalty associated with the additional jump parameters. The improvement is particularly pronounced for the OMXH25 and FTSE100, highlighting the empirical contribution of incorporating jumps into the fractional diffusion framework.

Collectively, the validation results support the empirical usefulness of the MFMJD model, particularly for the Finnish equity market, while identifying limitations in the representation of return variability, negative asymmetry, and extreme downside risk.

\section{Financial and Arbitrage Implications}

\subsection*{Implications for Risk Management} 
The results demonstrate that risk management frameworks should account simultaneously for diffusion risk, persistence risk, and shock risk. Ignoring long-memory dynamics may lead to underestimation of the duration and impact of adverse market events. 

\subsection*{Implications for Arbitrage-Free Modeling} 
The semimartingale-compatible estimates obtained for OMXH25 and FTSE100 support the application of classical arbitrage-free valuation methods. By contrast, the rougher dynamics observed for the S\&P500 suggest the potential relevance of alternative modeling approaches capable of accommodating stronger non-semimartingale effects.

\subsection*{Implications for International Diversification} 
The observed synchronization of jumps implies that diversification benefits may diminish during periods of market stress. When shocks are transmitted simultaneously across multiple markets, international portfolios may become increasingly exposed to systemic risk. 

\subsection*{Implications for the Finnish Equity Market} The results have important implications for the Finnish equity market and its stakeholders. The strong persistence observed in OMXH25 ($H=0.7841$) suggests that market trends and shocks may have longer-lasting effects in Finland than in the UK and US markets. 

For Finnish households, whose savings are increasingly invested through equities, mutual funds, pension funds, and equity savings accounts, persistent market movements can significantly influence wealth accumulation and long-term returns. 

For domestic institutional investors and pension insurers, the findings imply that traditional risk models based solely on short-term volatility may underestimate the effects of persistent market dynamics. Risk management and portfolio allocation decisions should therefore account for long-memory effects in addition to conventional market risk. The semimartingale-compatible behavior identified in OMXH25 supports the continued use of arbitrage-free pricing and hedging frameworks by Finnish financial institutions. However, the presence of jump risk and synchronized shocks highlights the need for robust stress-testing and tail-risk management practices. 

For international investors, the persistence observed in the Finnish market may provide opportunities for medium-term investment strategies, while the evidence of cross-market shock transmission suggests that Finland remains strongly exposed to global financial developments. Overall, the findings indicate that the Finnish equity market combines persistent dynamics with international integration, making both long-memory effects and global shocks relevant for market participants and financial institutions.

\section{Conclusion}
This study applied the Mixed Fractional Merton Jump Diffusion model to investigate the dynamics of the OMXH25, FTSE100, and S\&P500 equity markets. The results provide evidence of significant long-memory behavior in all three markets, with OMXH25 exhibiting the strongest persistence. 

The analysis further reveals notable differences in market roughness, semimartingale compatibility, and shock dynamics. The estimated Hurst exponents suggest semimartingale-compatible behavior for OMXH25 and FTSE100, whereas S\&P500 exhibits comparatively rougher dependence structures. 

In addition, cross-market synchronization of jump events highlights the importance of global shock transmission within modern financial systems. 

Finally, the variance decomposition demonstrates that market uncertainty originates from three principal channels: diffusion risk, long-memory risk, and jump-induced shock risk. Collectively, these findings emphasize the importance of simultaneously accounting for persistence, roughness, semimartingale structure, and discontinuous shocks when modeling equity-market dynamics within the MFMJD framework.

\bibliographystyle{siam}
\bibliography{Biblog1}
\end{document}